\documentclass[aps,prc,preprint,nofootinbib,amsmath,amssymb,showpacs,preprintnumbers,superscriptaddress]{revtex4-2}
\usepackage{CJK}
\usepackage{graphicx}% Include figure files
\usepackage{dcolumn}% Align table columns on decimal point
\usepackage{bm}% bold math
\usepackage{color}
\usepackage{orcidlink}
\usepackage{hyperref}% add hypertext capabilities
\begin{document}
\begin{CJK*}{UTF8}{}
\title{Neural-network variational Monte Carlo calculations of \\
$n$-$^3$H and $n$-$^4$He scattering in harmonic potential traps}% Force line breaks with \\
\author{Yilong Yang\orcidlink{0000-0002-5065-1309} ({\CJKfamily{gbsn}杨一龙})}
\affiliation{State Key Laboratory of Nuclear Physics and Technology, School of Physics, Peking University, Beijing 100871, China}
\affiliation{Ruhr-Universit\"at Bochum, Fakult\"at f\"ur Physik und Astronomie, Institut f\"ur Theoretische Physik II, D-44780 Bochum, Germany}

\author{Pengwei Zhao\orcidlink{0000-0001-8243-2381}  ({\CJKfamily{gbsn}赵鹏巍})}
\email{pwzhao@pku.edu.cn}
\affiliation{State Key Laboratory of Nuclear Physics and Technology, School of Physics, Peking University, Beijing 100871, China}

\begin{abstract}
The $^4$H and $^5$He systems confined in harmonic potential traps are solved using the neural-network variational Monte Carlo approach with the AV18 Hamiltonian.
The low-energy elastic $n$-$^3$H and $n$-$^4$He scattering phase shifts are extracted from the energy spectra of the trapped systems.
The obtained phase shifts are in excellent agreement with the existing results using the same AV18 Hamiltonian.
This study offers an essential test of the harmonic potential trap method to derive elastic many-body scattering phase shifts, establishing a firm basis for using this method to extend \emph{ab initio} bound-state techniques to nuclear many-body scattering problems.
\end{abstract}

\maketitle
\end{CJK*}
%*********************************************************%
%---------------------Introduction------------------------%
%*********************************************************%
\section{Introduction}
A fundamental goal of \emph{ab initio} nuclear theory is to provide a unified understanding of the nuclear structure and reactions starting from the underlying interactions between nucleons.
In the past two decades, remarkable progress in nuclear \emph{ab initio} theory has been driven by the widespread use of nuclear effective field theories (EFTs) for systematically deriving the nuclear Hamiltonian~\cite{Epelbaum2009Rev.Mod.Phys.1773,Machleidt2011Phys.Rep.175,Hammer2020Rev.Mod.Phys.025004} and the rapid development of \emph{ab initio} methods for solving the corresponding nuclear many-body Schr\"odinger equation~\cite{Barrett2013Prog.Part.Nucl.Phys.131181,Carlson2015Rev.Mod.Phys.1067, NLEFT, Hergert2020Front.Phys.}.
Such a combination has achieved great success in describing many nuclear-structure properties from light to medium-mass nuclei.

The \emph{ab initio} calculations of nuclear reactions or scattering have been investigated to a lesser extent than those for nuclear structure.
This is because solving scattering problems requires an accurate treatment of the continuum, while most existing techniques are designed for bound-state problems; in most cases, they only solve the ground state and low-lying discrete excited states.
Many \emph{ab initio} calculations of nuclear scattering have focused on $A\leq 5$ systems.
Among these, the hyperspherical harmonic methods~\cite{Marcucci2020Front.Phys.69, Marcucci2009PhysRevC.80.034003, Kievsky2010PhysRevC.81.034002, Barletta2009Phys.Rev.Lett.103.090402,Kievsky2020PhysRevC.102.034007,Viviani2011PhysRevC.84.054010,Viviani2017PhysRevC.95.034003,Viviani2023PhysRevLett.130.122501} and the Alt-Grassberger-Sandhas equations~\cite{Deltuva2005PhysRevC.72.054004,Deltuva2005PhysRevLett.95.092301,Deltuva2014PhysRevLett.113.102502,Deltuva2015Phys.Lett.B285289,Deltuva2015PhysRevC.91.034001,Deltuva2017PhysRevC.95.024003} are routinely used to solve $A\leq 4$ scattering.
In addition, the Faddeev-Yakubovsky (FY) equations have been used to describe scattering systems up to $A=5$~\cite{Lazauskas2004PhysRevC.70.044002,Lazauskas2005PhysRevC.71.034004,Lazauskas2009PhysRevC.79.054007,Lazauskas2012PhysRevC.86.044002,Lazauskas2018PhysRevC.97.044002,Lazauskas2020Front.Phys.}.
The quantum Monte Carlo (QMC) approaches, combined with a spherical particle-in-a-box framework, are able to calculate low-energy elastic $n$-$^3$H~\cite{Flores2023Phys.Rev.C034001} and $n$-$^4$He scattering~\cite{Carlson1987Phys.Rev.C2731, Nollett2007Phys.Rev.Lett.022502, Lynn2016Phys.Rev.Lett.062501, Lynn2017Phys.Rev.C054007, Flores2025Phys.Rev.C014008}.
In particular, the QMC results find good agreement with the HH solutions for $n$-$^3$H scattering and the FY solutions for $n$-$^4$He scattering, all using the same AV18 Hamiltonian~\cite{Wiringa1995Phys.Rev.C38}.
The $n$-$^4$He scattering has also been studied based on the no-core shell model (NCSM) method~\cite{Shirokov2018Phys.Rev.C044624,Kravvaris2020Phys.Rev.C024616} and the nuclear lattice effective field theory (EFT) method~\cite{elhatisari2025arXiv}.
For $A>5$ scattering problems, only certain scattering systems were studied~\cite{Navratil2016Phys.Scr.053002,Quaglioni2008Phys.Rev.Lett.092501,Navratil2010PhysRevC.82.034609,Baroni2013PhysRevLett.110.022505,McCracken2021PhysRevC.103.035801,Hebborn2022PhysRevLett.129.042503,Elhatisari2015Nature111,Elhatisari2022JHEP1}.
In general, achieving accurate \emph{ab initio} calculations of the scattering processes beyond $A=5$ is still very challenging.

The development of \emph{ab initio} methods for nuclear many-body scattering is essential for refining our understanding of nuclear interactions and, at the same time, improving the predictions of crucial cross sections relevant to nuclear astrophysics.
Especially, it would be significant if existing bound-state \emph{ab initio} frameworks, which have broad applicability, could be adapted for reliable calculations of nuclear scattering.

The harmonic potential trap approach~\cite{Busch1998FoundationsofPhysics549, Suzuki2009Phys.Rev.A033601} provides a promising way to bridge the bound-state \emph{ab initio} techniques and nuclear scattering observables: it uses bound-state techniques to compute discrete energy levels for the projectile-target clusters confined in a harmonic oscillator (HO) potential and then extracts free-space scattering observables from the levels with the so-called Busch-Englert-Rza\.{z}ewski-Wilkens (BERW) formula~\cite{Busch1998FoundationsofPhysics549, Suzuki2009Phys.Rev.A033601}.
This approach is in a similar spirit to the finite-volume L\"uscher method~\cite{Luescher1991Nucl.Phys.B531578} routinely used in lattice quantum chromodynamics (QCD) to extract hadronic scattering observables. 
Unlike the L\"uscher method, however, the HO potential trap preserves rotational and translational invariance.
The BERW formula has been combined with the stochastic variational method, providing a good description of $s$-wave scattering lengths for several $A\leq 4$~\cite{Schaefer2023PhysRevC.107.064001} and $A=5$ scattering~\cite{Bagnarol2023Phys.Lett.B138078} based on pionless EFT.
In Ref.~\cite{Yang2025Phys.Rev.Lett.135.172502}, the QMC method is combined with the BERW formula to compute $D$-wave $n$-$^4$He phase shifts, demonstrating that peripheral $n$-$^4$He scattering at low energies can serve as a sensitive and clean probe of the long-range three-nucleon forces.
Recently, the BERW formula was generalized to the case of two charged particles' scattering~\cite{Guo2021PhysRevC.103.064611, Zhang2024Phys.Lett.B138490, Bagnarol2025Phys.Lett.B139230} and applied to charged particles' scattering with $A\leq 5$~\cite{Rojik2025arXiv,avraham2025arXiv}.

The BERW formula for extracting scattering observables introduces systematic uncertainties at finite scattering energies, which result from modifications to the scattering system caused by external HO traps; see Ref.~\cite{Zhang2020Phys.Rev.C051602} for an EFT-based derivation.
The systematic uncertainties originate from two sources: The external HO trap, being nonzero anywhere, affects (1) the interaction between the projectile and the target and (2) the many-nucleon wave function of the projectile and/or the target.
While the first source of uncertainty is rather well studied in two-body scattering~\cite{Luu2010Phys.Rev.C82.034003, Zhang2020Phys.Rev.C051602, Li2021Phys.Rev.C104.044001, Zhang2024Phys.Lett.B138490, Bagnarol2025Phys.Lett.B139230}, the second source of uncertainty remains unexplored, and a rigorous test of the BERW formula in nuclear many-body scattering is still missing.
In this work, we fill this gap and benchmark the accuracy of the BERW formula in the $n$-$^3$H and $n$-$^4$He elastic scattering, leveraging the existing accurate solutions using the AV18 Hamiltonian~\cite{Viviani2011PhysRevC.84.054010, Lazauskas2020Front.Phys., Flores2023Phys.Rev.C034001, Flores2025Phys.Rev.C014008}.

The \emph{ab initio} framework employed in the present calculations is neural-network variational Monte Carlo (VMC-NN), which combines variational Monte Carlo (VMC) and neural-network wave function ans\"atzes.
It leverages the ability of artificial neural networks to compactly represent quantum many-body wave functions~\cite{Carleo2017}.
Within this framework, early studies explored the Slater-Jastrow ans\"atze based on neural networks to solve simplified nuclear Hamiltonians derived from pionless EFT~\cite{Adams2021Phys.Rev.Lett.022502,Yang2022Phys.Lett.B137587}.
Subsequently, the Slater-Jastrow ans\"atze was improved by introducing augmented Slater determinants with hidden nucleons~\cite{Lovato2022}, the spin-isospin-dependent backflow transformation~\cite{Yang2023Phys.Rev.C034320}, and Pfaffians~\cite{Fore2025Commun.Phys.108}.
While the above studies only addressed simplified pionless interactions, the neural-network wave function ans\"atzes suitable for solving realistic interactions have also been developed recently.
A wave function ans\"atze, comprising a Jastrow correlator constructed from two-body spin-isospin operators and neural-network correlation functions, was developed in Refs.~\cite{Yang2025ChinesePhys.Lett.051201, Yang2025Phys.Rev.Lett.135.172502}.
It was further improved by the use of multiple Jastrow correlators and three-body spin-isospin operators, enabling accurate variational solutions of $A\leq 7$ systems with realistic interactions~\cite{yang2025arXiv2509.01303}.
See Ref.~\cite{lovato2026arXiv} for a recent review on the application of neural networks to solving the nuclear many-body problem.

In this work, the low-lying states of $^4$H and $^5$He trapped in HO potentials are calculated using the VMC-NN method.
Then, from the computed energy spectra, the phase shifts of $n$-$^3$H and $n$-$^4$He elastic scattering are extracted using the BERW formula.
Finally, the obtained phase shifts are compared to the existing results from the hyperspherical harmonics~\cite{Viviani2011PhysRevC.84.054010}, Faddeev-Yakubovsky~\cite{Lazauskas2020Front.Phys.}, and quantum Monte Carlo calculations~\cite{Flores2023Phys.Rev.C034001,Flores2025Phys.Rev.C014008}.
These calculations employ the same AV18 Hamiltonian~\cite{Wiringa1995Phys.Rev.C38} and address the scattering problem by imposing appropriate boundary conditions.
Section~\ref{sec.II.A} outlines the extraction of scattering phase shifts through the BERW formula.
Section~\ref{sec.II.B} describes the neural-network wave function ans\"atze for the VMC-NN calculations.
Section~\ref{sec.III} describes the numerical details on the training procedure of the neural networks.
In Sec.~\ref{sec.IV.A}, the accuracy of the energies computed from the VMC-NN calculations is validated.
Section~\ref{sec.IV.B} presents the calculated $n$-$^3$H and $n$-$^4$He scattering phase shifts using the AV18 Hamiltonian.
Finally, in Sec.~\ref{sec.V}, we provide a summary of our findings and an outlook on future applications of the BERW formula combined with VMC-NN calculations.

%*********************************************************%
%----------------Theoretical framework--------------------%
%*********************************************************%
\section{Theoretical Framework}
\subsection{The harmonic potential trap approach to low-energy scattering}\label{sec.II.A}
To calculate scattering phase shifts, we first convert the $A$-body scattering problem to a bound-state problem by placing the projectile-target system ($p$-$t$) in a harmonic oscillator trap. 
This is achieved by adding a two-body HO potential on top of the nuclear Hamiltonian
\begin{equation}\label{eq.HO}
    V_{\rm HO}=\sum_{i<j}\frac{1}{2}\frac{m_N}{A}\omega^2 r_{ij}^2,
\end{equation}
where $m_N$ is the nucleon mass, $\omega$ the HO frequency, $\bm r_{ij}=\bm r_i-\bm r_j$, and $r_{ij}=|\bm r_{ij}|$ the distance between two nucleons.
Then, the BERW formula~\cite{Busch1998FoundationsofPhysics549, Suzuki2009Phys.Rev.A033601} relates the free-space phase shifts to the spectrum of the confined $A$-body systems
\begin{equation}\label{eq.BERW}
k^{2l+1}\cot\delta_l(k)=(-)^{l+1}\left(4\mu\omega\right)^{l+\frac{1}{2}}\frac{\Gamma\left(\frac{3+2l}{4}-\frac{\epsilon^\omega_{J^\pi}}{2\omega}\right)}{\Gamma\left(\frac{1-2l}{4}-\frac{\epsilon^\omega_{J^\pi}}{2\omega}\right)},
\end{equation}
where $\epsilon^\omega_{J^\pi}$ is the center-of-mass energy, $l$ is the relative angular momentum between the projectile and target, $k=\sqrt{2\mu\epsilon^\omega_{J^\pi}}$ is the center-of-mass momentum, and $\mu$ is the reduced mass.
The center-of-mass energy is extracted from 
\begin{equation}
    \epsilon_{J^\pi}^\omega=E^\omega_{J^\pi}(A)-E^\omega(p)-E^\omega(t)
\end{equation}
with $E^\omega_{J^\pi}(A)$ the energy of the trapped $A$-body eigenstate with quantum number $J^\pi$.
$E^\omega(p)$ and $E^\omega(t)$ are the ground-state energies of the projectile and the target, respectively, confined in the HO trap.
For $n$-$^3$H scattering, $\epsilon^\omega_{J^\pi}=E^\omega(^4{\rm H})-E^\omega(^3{\rm H})$; for $n$-$^4$He scattering, $\epsilon^\omega_{J^\pi}=E^\omega(^5{\rm He})-E^\omega(^4{\rm He})$.
$E^\omega(n)=0$ for a single neutron, because the HO potential in Eq.~\eqref{eq.HO} is a two-body potential.
As Eq.~\eqref{eq.BERW} is only applicable to uncoupled-channel scattering, for $n$-$^3$H scattering, the phase shifts of uncoupled channels, $^1S_0$ and $^3P_0$, are extracted in the present work.

The crucial assumption underlying the BERW formula is that the HO potential may be neglected in the interaction range~\cite{Suzuki2009Phys.Rev.A033601}. 
Therefore, the values of the HO frequency $\omega$ should be chosen such that the oscillator length $b=\sqrt{2/(m_N\omega)}$ of the HO trap is sufficiently large compared with the $NN$ interaction range $\sim m_\pi^{-1}=1.4$ fm. 
In addition, the scattering energy should be kept below the inelastic threshold, above which the single-channel BERW formula used here is not applicable. In the present calculations, we have adopted $\omega=0.5$--9 MeV, which corresponds to $b=13$--3 fm. 
For each scattering channel, the $\omega$ values are selected to be low enough so that the scattering energies are below the inelastic threshold.

\begin{figure}[!htbp]
    \centering
    \includegraphics[width=0.5\linewidth]{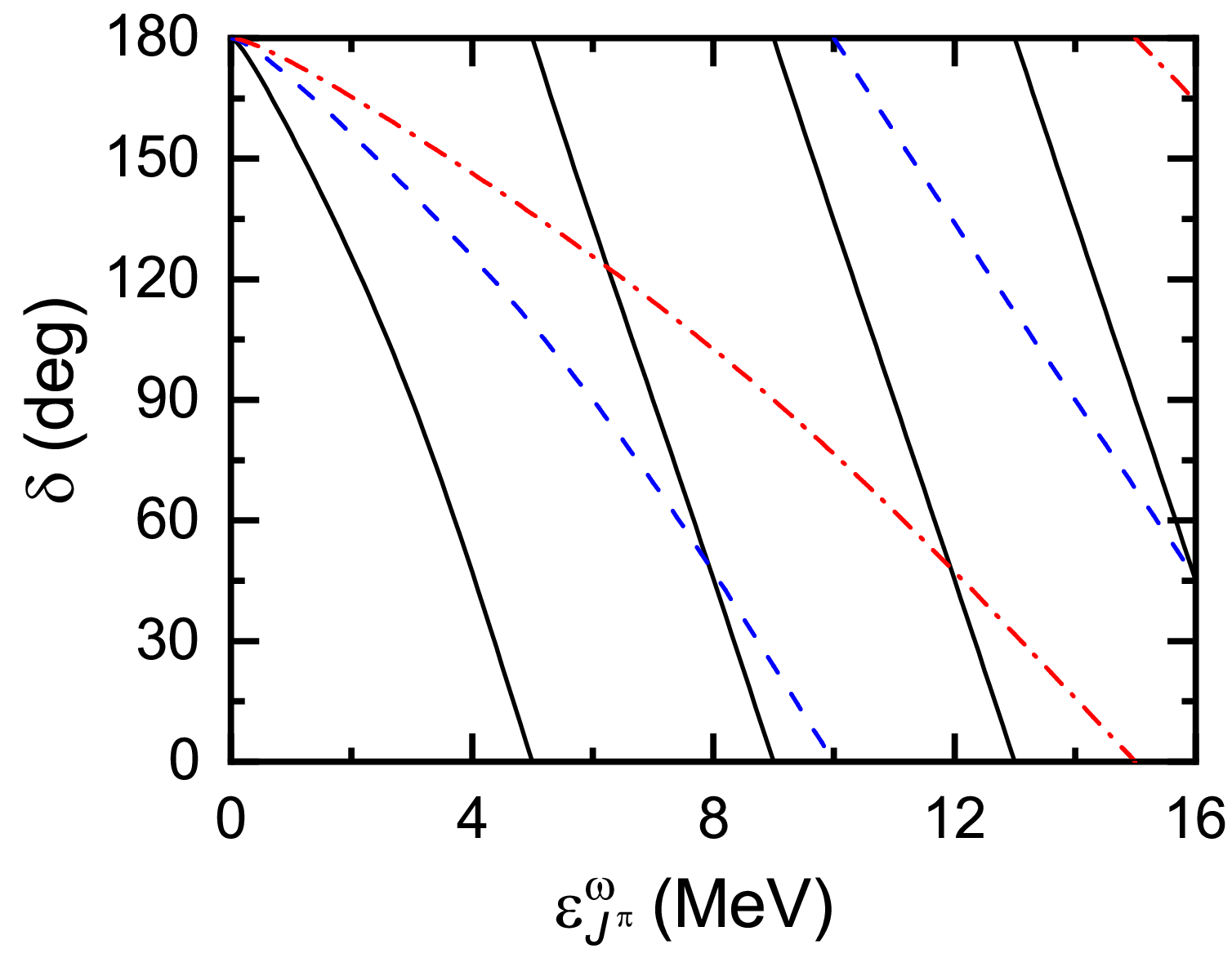}
    \caption{The phase shifts as functions of the center-of-mass energy from the BERW formula [Eq.~\eqref{eq.BERW}] with $\omega=2$ MeV (solid), $\omega=4$ MeV (dashed), and $\omega=6$ MeV (dashed-dot).}
    \label{fig.BERW_illustration}
\end{figure}
Figure~\ref{fig.BERW_illustration} depicts the phase shifts as functions of the center-of-mass energy $\epsilon^\omega_{J^\pi}$ from the BERW formula with different $\omega$ values for $P$-wave $n$-$^4$He scattering.
When $\epsilon^\omega_{J^\pi}$ is solved for the trapped $^5$He system with a given $\omega$, it is then mapped to the phase shift $\delta(\epsilon^\omega_{J^\pi})$.
Since the spectrum of the trapped Hamiltonian is discrete, only discrete points on each curve correspond to eigenstates of an actual trapped system.
For example, when there is no nuclear interaction at all, $\epsilon^\omega_{J^\pi}$ will equal the HO eigenenergy $(2n+5/2)\omega$ with $n\geq 0$ an integer, and the corresponding phase shift given by the BERW formula is indeed $\delta(\epsilon^\omega_{J^\pi})=0$.
When the nuclear interaction is slightly attractive (repulsive), $\epsilon^\omega_{J^\pi}$ will be shifted to values smaller (larger) than $(2n+5/2)\omega$, leading to positive (negative) phase shifts.

\subsection{Neural-network variational Monte Carlo}\label{sec.II.B}
We solve the lowest state with a given quantum number $J^\pi$ of the trapped systems by VMC calculations with neural-network wave function ans\"atze
\begin{eqnarray}
    E_0=\min_{\Psi}\frac{\langle \Psi|H|\Psi\rangle}{\langle\Psi|\Psi\rangle}.
\end{eqnarray}
We adapt the wave function ans\"atze in Ref.~\cite{yang2025arXiv2509.01303}, originally developed for bound-state problems, to the present scattering problems. 
The neural-network wave function ansatz for $^4$H or $^5$He reads
\begin{equation}\label{eq.ansatz}
|\Psi\rangle=\prod_{n=1}^{n_J}\left[1+\sum_{i<j}\left(\mathcal{U}^{(n)}_{ij}+\sum_{k\neq i,j}\mathcal{V}^{(n)}_{ij;k}\right)\right]|\Phi\rangle_{JM}.
\end{equation}
It is factorized into a sequence of $n_J$ correlators that incorporate two- and three-body correlations, and an antisymmetric part $|\Phi\rangle_{JM}$ that controls the quantum number of the scattering process.
The two- and three-body correlators take the form
\begin{equation}\label{eq.corr}
    \begin{split}
        \mathcal{U}^{(n)}_{ij}&=\sum_{p=2}^6 u^{(n)}_p(r_{ij};\{r_{ik},r_{jk}\}_{k\neq i,j}) O^p_{ij},\\
        \mathcal{V}^{(n)}_{ij;k}&=\sum_{q=1}^8\left[v^{(n)}_q(r_{ij},r_{ik},r_{jk})\tilde{O}_{ijk}^q+v^{(n)}_q(r_{ij},r_{jk},r_{ik})\tilde{O}_{jik}^q\right],
    \end{split}
\end{equation}
where $O^p_{ij}$ and $\tilde{O}_{ijk}^q$ consist of all the linearly independent local operators built from the spin-isospin Pauli matrices of the nucleon pair $(i,j)$ that are allowed by the symmetries. The correlation functions $u^{(n)}$ and $v^{(n)}$ are parametrized by neural networks.

Specifically, the two-body spin-isospin operators read
\begin{equation}\label{eq.Oij}
    O_{ij}^{p={2\text{-}6}}=\bm\tau_i\cdot\bm\tau_j,\ \bm\sigma_i\cdot\bm\sigma_j,\ \bm\sigma_i\cdot\bm\sigma_j\bm\tau_i\cdot\bm\tau_j,\ 
  \bm\sigma_i\cdot \bm r_{ij}\bm\sigma_j\cdot \bm r_{ij},\ \bm\sigma_i\cdot \bm r_{ij}\bm\sigma_j\cdot \bm r_{ij}\bm\tau_i\cdot\bm\tau_j
\end{equation}
with $\bm\sigma$ and $\bm\tau$ the spin and isospin Pauli operators, respectively.
The corresponding correlation functions take the form
\begin{equation}
    u^{(n)}_p(r_{ij};\{r_{ik},r_{jk}\}_{k\neq i,j})=w_{\mathcal{U},p}^{(n)}\ \rho_{\mathcal{U},p}^{(n)}\left(r_{ij},\ \sum_{k\neq i,j}\phi_{\mathcal{U}}^{(n)}(\bm R_{ijk}){{\rm e}^{-\alpha_{\rm corr}\bm R_{ijk}^2}}+(i\leftrightarrow j)\right) {\rm e}^{-\alpha_{\rm corr} r_{ij}^2},
\end{equation}
where $\bm R_{ijk}=(r_{ij},r_{ik},r_{jk})$, $w_{\mathcal{U},p}^{(n)}$ are trainable weights, and $\rho_{\mathcal{U}}^{(n)}$ and $\phi_{\mathcal{U}}^{(n)}$ are feedforward neural networks.
Compared to the ans\"atze in Ref.~\cite{yang2025arXiv2509.01303}, the Gaussian functions with $\alpha_{\rm corr}=0.1$ fm$^{-2}$ are added to ensure that the correlations are cut off at large distances to preserve the correct asymptotic behavior of the wave function.

The three-body spin-isospin operators read
\begin{equation}\label{eq.Oijk}
    \begin{split}
    \tilde{O}^{q=1\text{-}8}_{ijk}&=\left\{\bm\sigma_i\cdot\bm r_{ik}\bm\sigma_j\cdot\bm r_{ik},\ \bm\sigma_i\cdot\bm r_{ik}\bm\sigma_j\cdot\bm r_{jk},\ \bm\sigma_i\cdot\bm r_{jk}\bm\sigma_j\cdot\bm r_{ik},\ {\rm i}\bm\sigma_i\cdot(\bm r_{ij}\times\bm r_{ik})\right\}\otimes\{1,\ \bm\tau_i\cdot\bm\tau_j\}
    \end{split}
\end{equation}
and the corresponding correlation functions take the form
\begin{equation}
    v^{(n)}_q(\bm R_{ijk})=w_{\mathcal{V},q}^{(n)}\ \!\rho^{(n)}_{{\mathcal{V},q}}(\bm R_{ijk}) {\rm e}^{-\alpha_{\rm corr}\bm R_{ijk}^2},
\end{equation}
where $w_{\mathcal{V},q}^{(n)}$ are trainable weights, and $\rho_{\mathcal{V}}^{(n)}$ is a feedforward neural network.

The antisymmetric part $|\Phi\rangle_{JM}$ exhibits a cluster structure, partitioning into a scattered neutron ($n$) and a $^3$H or $^4$He cluster ($i\in \{c\}$),
\begin{equation}\label{eq.phi}
    |\Phi\rangle_{JM}=\mathcal{A}\left\{\mathcal{W}(\bar{\bm r}_{\{c\}},\bar{\bm r}_{n})\left[|\Phi_c(\bar{\bm r}_{\{c\}})\rangle\otimes|\phi_n(\bar{\bm r}_{n})\rangle\right]_{LSJM} \right\}
\end{equation}
with $\bar{\bm r}=\bm r-\bm R_c$ denoting the position with respect to the center-of-mass position of the cluster, $\bm R_c=\frac{1}{A-1}\sum_{i\in \{c\}}\bm r_i$.
$|\Phi\rangle_{JM}$ is antisymmetrized over all partitions ($\mathcal{A}$ is the antisymmetrization operator).
$\phi_n$ and $\Phi_{c}$ are the reference neutron and cluster wave functions, respectively, and they are coupled to appropriate angular momentum quantum numbers $LSJM$.
$\mathcal{W}$ represents the correlation between the neutron and the cluster.

Specifically, the neutron wave function is the eigenfunction of the HO trap with frequency $\omega$:
\begin{equation}\label{eq.phi_n}
    |\phi_n\rangle=R_{0L}(\bar{r}_n) Y_{LM_L}(\hat{\bar{\bm r}}_{n})|\chi_n\rangle
\end{equation}
with $R_{0L}$ the radial function of the HO solution, $Y_{LM_L}$ the spherical harmonics, and $\chi=\,\uparrow,\downarrow$.
The cluster wave function is a product of a correlation function and a spin-isospin part
\begin{equation}
    |\Phi_{^3{\rm H}}\rangle={\rm e}^{\mathcal{F}(\bar{\bm r}_{\{\rm c\}})}\mathcal{A}|\uparrow_n\downarrow_n\chi_p\rangle,\quad |\Phi_{^4{\rm He}}\rangle={\rm e}^{\mathcal{F}(\bar{\bm r}_{\{\rm c\}})}\mathcal{A}|\uparrow_n\downarrow_n\uparrow_p\downarrow_p\rangle
\end{equation}
with
\begin{eqnarray}
    \mathcal{F}(\bar{\bm r}_{\{\rm c\}})=\rho_\mathcal{F}\left(\sum_{i<j\in \{c\}}\phi_\mathcal{F}(r_{ij})\right)-\alpha_c \sum_{i\in \{c\} }\bar{\bm r}_i^2.
\end{eqnarray}
Here, $\rho_{\mathcal{F}}$ and $\phi_{\mathcal{F}}$ are two feedforward neural networks, and the second term is introduced to confine the nucleons of the cluster within a finite volume; we take $\alpha_c=0.05$ fm$^{-2}$.
The neutron-cluster correlation function $\mathcal{W}$ takes the form
\begin{equation}
    \mathcal{W}(\bar{\bm r}_{\{c\}},\bar{\bm r}_{n})=1+w_\mathcal{W} \rho_\mathcal{W}\left(\bar{r}_{n},\sum_{i\in \{c\}}\phi_\mathcal{W}(|\bar{\bm r}_n-\bar{\bm r}_i|)\right),
\end{equation}
where $w_\mathcal{W}$ is a trainable weight, and $\rho_{\mathcal{W}}$ and $\phi_{\mathcal{W}}$ are two feedforward neural networks.

Finally, we mention that the ansatz [Eq.~\eqref{eq.ansatz}] has the appropriate asymptotic behavior.
When the distance between the neutron and the cluster is very large, the wave function factorizes into a product of the wave functions of the neutron and the cluster:
\begin{equation}\label{eq.asym}
    \begin{split}
    &\lim_{\bar{r}_n\rightarrow\infty}|\Psi_{^4{\rm H}}\rangle\propto [|\Psi_{^3{\rm H}}(\bar{\bm r}_{\{c\}})\rangle\otimes |\phi_n(\bar{\bm r}_n)\rangle]_{LSJM},\\
    &\lim_{\bar{r}_n\rightarrow\infty}|\Psi_{^5{\rm He}}\rangle\propto [|\Psi_{^4{\rm He}}(\bar{\bm r}_{\{c\}})\rangle\otimes |\phi_n(\bar{\bm r}_n)\rangle]_{LSJM}.
    \end{split}
\end{equation}

\section{Numerical details}\label{sec.III}

The neural-network wave function is trained using the stochastic reconfiguration method~\cite{Sorella2005Phys.Rev.B241103, Yang2023Phys.Rev.C034320} that minimizes the energy expectation value iteratively. 
During each training iteration, the energy is calculated on a sample of spatial configurations, dubbed ``walkers''~\cite{Carlson1991.171189},
\begin{eqnarray}
    E=\int{\rm d}\bm R\ P(\bm R)E(\bm R)\simeq \frac{1}{N}\sum_{\bm R\sim P(\bm R)}E(\bm R),
\end{eqnarray}
where $\bm R=(\bm r_1,\ldots,\bm r_A)$ and 
\begin{eqnarray}
    P(\bm R)=\frac{\Psi^\dagger(\bm R)\Psi(\bm R)}{\int{\rm d}\bm R\ \Psi^\dagger(\bm R)\Psi(\bm R)},\quad E(\bm R)=\frac{\Psi^\dagger(\bm R)H\Psi(\bm R)}{\Psi^\dagger(\bm R)\Psi(\bm R)}.
\end{eqnarray}
The configurations are distributed according to $P(\bm R)$ and are generated using the standard Metropolis-Hastings Markov chain Monte Carlo algorithm~\cite{Metropolis1953TheJournalofChemicalPhysics21.10871092, Hastings1970Biometrika57.97109}, as detailed in the following.
Initially, a number of $N_{\rm batch}$ walkers are sampled from a normal distribution with variance of $1$ fm$^2$.
After performing $N_{\rm therm}$ thermalization steps required to equilibrate the Markov Chain, the Metropolis-Hastings algorithm produces walkers distributed according to $P(\bm R)$.
Then, the walkers are measured (i.e., calculating energy and other required quantities) every $N_{\rm void}$ void steps to avoid the correlation between successive Metropolis-Hastings steps.
Finally, we perform $N_{\rm meas}$ measurements to obtain a total of $N=N_{\rm batch}\times N_{\rm meas}$ configurations.
To improve the overall efficiency of the training, we only perform thermalization every $N_{\rm iter}$ training iterations.
In the present calculations, we use $N_{\rm therm}=5000$, $N_{\rm void}=50$, and $N_{\rm iter}=10$.

The trial wave function consists of neural-network correlators $\mathcal{U}$, $\mathcal{V}$, $\mathcal{W}$, and $\mathcal{F}$.
For the correlators $\mathcal{U}$, $\mathcal{W}$, and $\mathcal{F}$, each includes two feed-forward neural networks, $\rho_\mathcal{X}$ and $\phi_\mathcal{X}$ with $\mathcal{X}=\mathcal{U}$, $\mathcal{W}$, and $\mathcal{F}$.
Each of these feed-forward neural networks comprises one fully connected hidden layer with 16 nodes.
The correlator $\mathcal{V}$ includes one feed-forward neural network $\rho_\mathcal{V}$, which comprises two fully connected hidden layers with 16 nodes.
The output dimensions of $\phi_\mathcal{U}$, $\phi_\mathcal{W}$, and $\phi_\mathcal{F}$ are taken to be $16$.
The output dimension of $\rho_\mathcal{W}$ and $\rho_\mathcal{F}$ is 1.
The output dimension of $\rho_\mathcal{U}$ is 5, corresponding to the five two-body spin-isospin operators with $p=2\text{--}6$ in Eq.~\eqref{eq.Oij}.
Similarly, the output dimension of $\rho_\mathcal{V}$ is 8, corresponding to the eight three-body spin-isospin operators with $q=1\text{--}8$ in Eq.~\eqref{eq.Oijk}.

For $^3$H and $^4$He, the feedforward neural networks are initialized with the default setting: (1) Glorot uniform initializer for the weights and (2) zero for the biases.
The trainable weights $w_{\mathcal{U}}^{(n)}$ and $w_{\mathcal{V}}^{(n)}$ are initialized to zero, which is crucial for the stability of the training.
%This is because an initial large value of $w_{\mathcal{U}}^{(n)}$ and $w_{\mathcal{V}}^{(n)}$ could lead to very strong tensor correlations that make the initial state significantly different from the desired ground state.
For the training of $^4$H and $^5$He, all trainable parameters, with the exception of those in the cluster-neutron correlations $\mathcal{W}$, are initialized to the values previously trained for their respective subclusters ($^3$H and $^4$He).
For the parameters in $\mathcal{W}$, the trainable weight $w_{\mathcal{W}}$ is initialized to zero, and the feed-forward neural network $\rho_\mathcal{W}$ is initialized with the default setting.

In the present calculation, we use the AV8$'$ Hamiltonian $H'$~\cite{Pudliner1997Phys.Rev.C1720} for the training of the neural-network wave functions, instead of using the full AV18 Hamiltonian $H$~\cite{Wiringa1995Phys.Rev.C38}, to reduce computational costs.
Their difference is computed perturbatively with $\langle H-H'\rangle$.
The AV8$'$ interaction selects the eight operators (charge-independent local and spin-orbit terms) from the 18 operators of the AV18 interaction.
The AV8$'$ interaction preserves the charge-independent average of the full AV18 interaction in $S$ and $P$ partial waves, as well as in the $^3D_1$ wave and its coupling to $^3S_1$.
In the present calculations, we focus only on the low partial waves of few-nucleon scattering, and we find overall small differences between the phase shifts from AV8$'$ and AV18.
Therefore, we refrain from the nonperturbative treatment of the higher-order derivative terms ($\bm L^2, (\bm L\cdot\bm S)^2$, ...) in the AV18 interaction to reduce computational costs and leave it for future work.
Similarly, for the electromagnetic interactions~\cite{Wiringa1995Phys.Rev.C38}, the one- and two-photon Coulomb terms ($V_{C1}$ and $V_{C2}$) are included for the training, and the remaining terms are treated perturbatively.

%*********************************************************%
%----------------Results and discussion-------------------%
%*********************************************************%
\section{Results and discussion}
\subsection{Energies of the trapped systems}\label{sec.IV.A}
\begin{figure}[!htbp]
    \centering
    \includegraphics[width=0.5\linewidth]{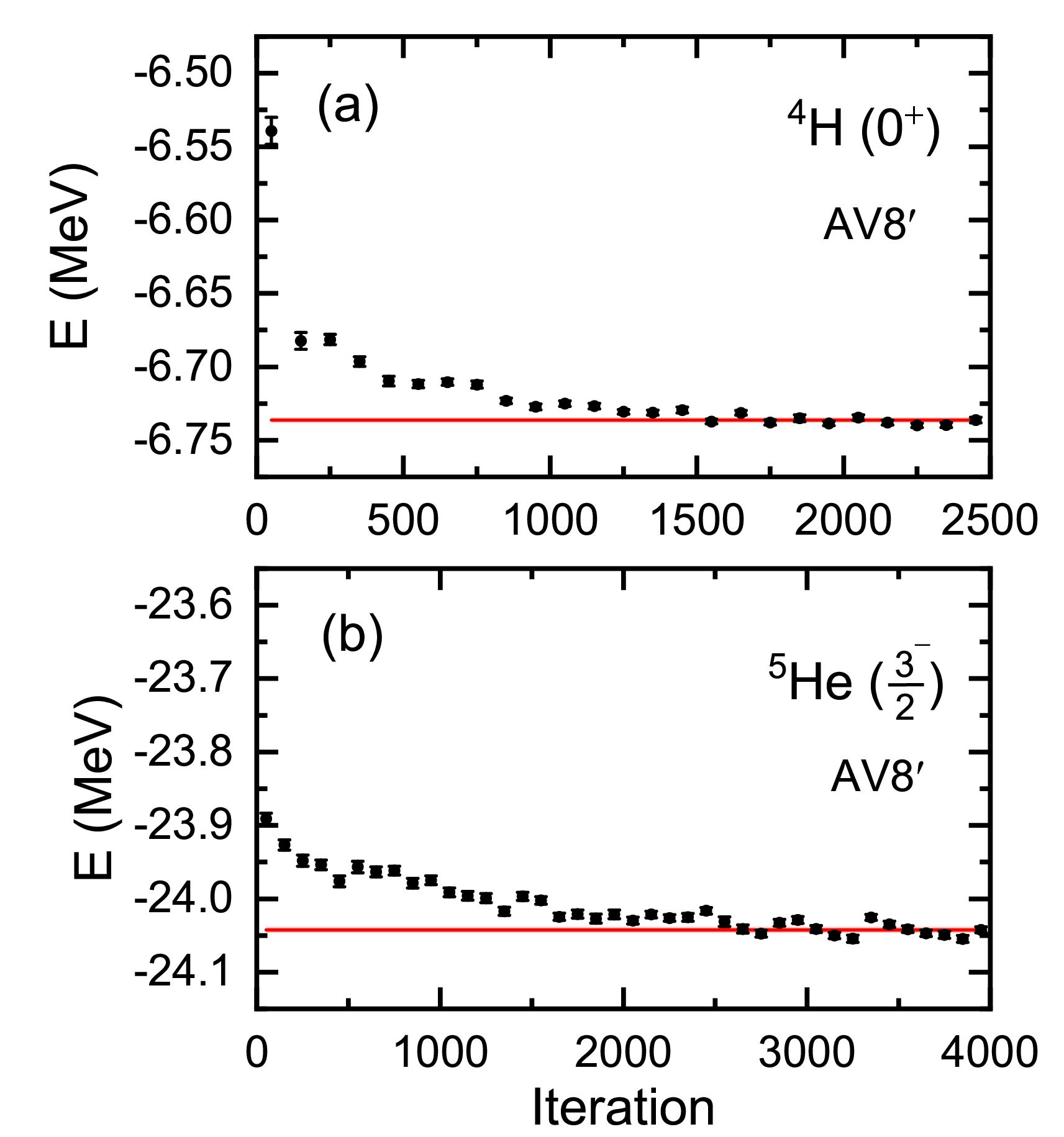}
    \caption{The energy expectation values for $^4$H$(0^+)$ and $^5$He$(\frac{3}{2}^-)$ in a HO trap with $\omega=0.5$ MeV, as functions of iteration step in the VMC-NN calculations with the AV8$'$ Hamiltonian. The black dots denote the average energy of the adjacent 100 steps (see text for details). The red lines and bands denote the final results for the eigenenergies.}
    \label{fig.train}
\end{figure}

In Fig.~\ref{fig.train}, the training procedure of VMC-NN calculations is shown for $^4$H and $^5$He in a HO trap with $\omega=0.5$ MeV.
Throughout the present work, the learning rate is taken to be $2\times10^{-4}$ and the number of sampled Monte Carlo configurations is $N=10^4$ in every iteration.
Each dot is obtained as the weighted average of every $N_{\rm iter}=10$ iteration of the adjacent 100 iterations, because thermalization of the Markov chain is performed only every $N_{\rm iter}$ iteration (see Sec.~\ref{sec.III}).
In the initial phase of the training, the energy expectation value is already quite close to the final converged energy.
This nice feature is attributed to the designed wave function form, which respects the asymptotic behavior of the system [Eq.~\eqref{eq.asym}], as well as the initialization that utilizes the previously trained subcluster's wave function.
The energy converges after approximately 2000 iterations for $^4$H and 3000 iterations for $^5$He.
The converged energies are shown by the red lines. 

\begin{figure}[!htbp]
    \centering
    \includegraphics[width=0.5\linewidth]{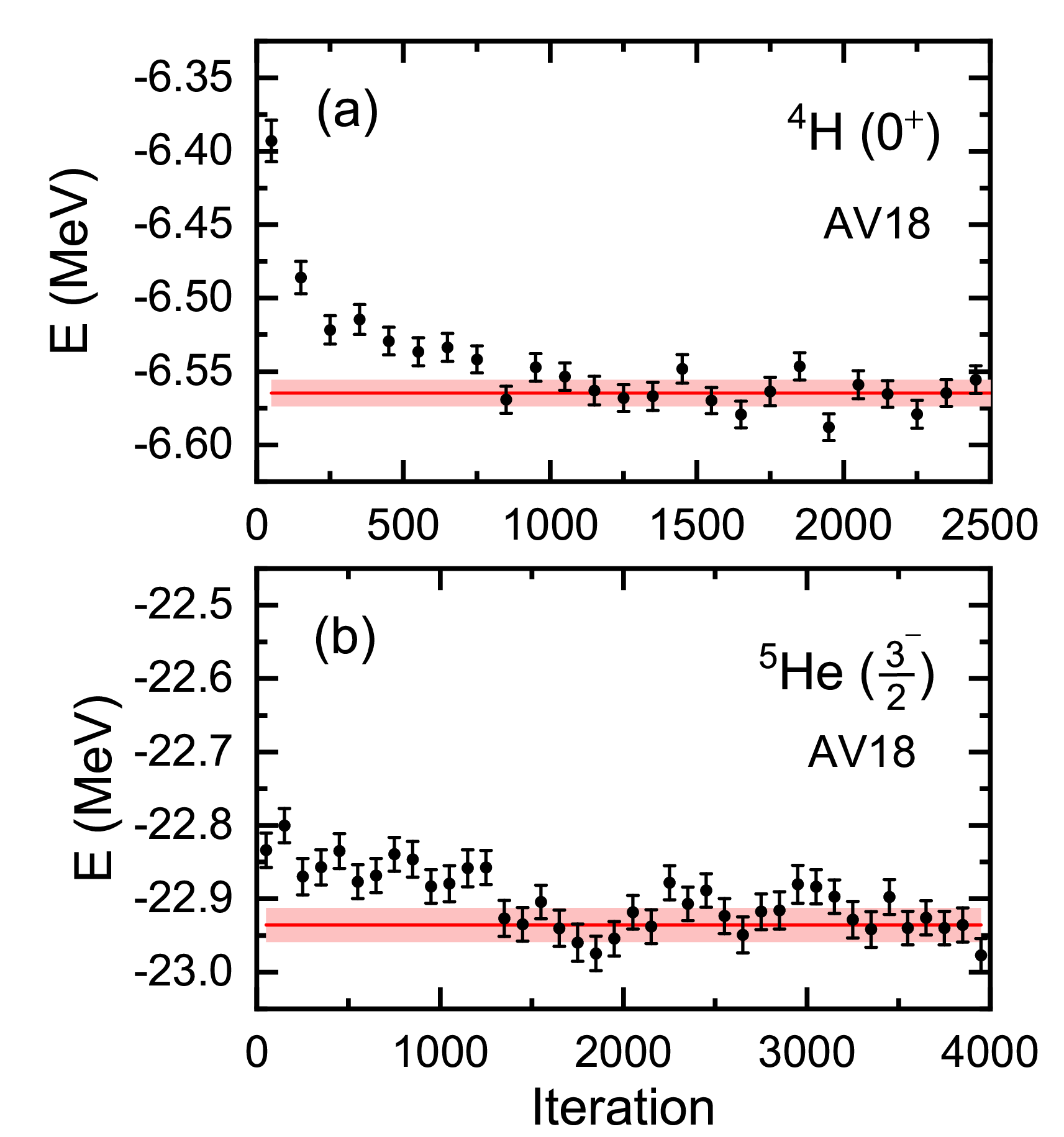}
    \caption{Same as Fig.~\ref{fig.train}, but for the energy expectation value of the AV18 Hamiltonian.}
    \label{fig.train_av18}
\end{figure}
In Fig.~\ref{fig.train_av18}, the expectation energy of the AV18 Hamiltonian is shown as a function of the training iteration.
The convergence is overall robust during the training.
Compared to the AV8$'$ energy $\langle H'\rangle$ shown in Fig.~\ref{fig.train}, the statistical error of the AV18 energy $\langle H\rangle$ is significantly larger.
This is because the AV8$'$ Hamiltonian $H'$ is employed in the variational procedure, which yields wave functions close to the eigenstate of $H'$ instead of the full AV18 Hamiltonian $H$.
The variance $\langle H^2\rangle-\langle H\rangle^2$ is therefore larger than $\langle H'^2\rangle-\langle H'\rangle^2$ and leads to a larger Monte Carlo statistical error of the evaluation of $\langle H\rangle$ than $\langle H'\rangle$.
In the future, this can be improved by directly employing the full AV18 Hamiltonian in the variation.

\begin{figure}[!htbp]
    \centering
    \includegraphics[width=0.4\linewidth]{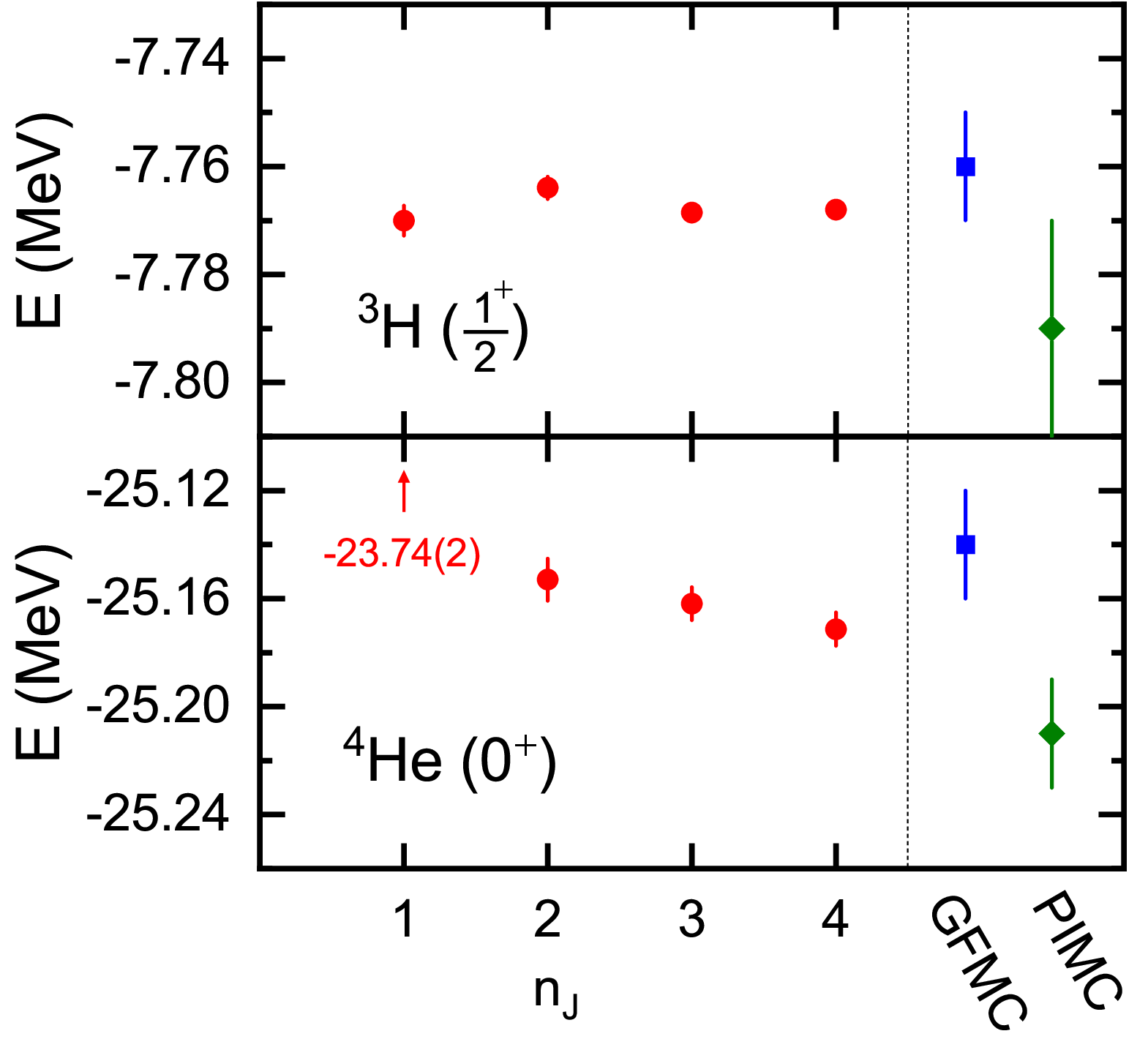}
    \includegraphics[width=0.4\linewidth]{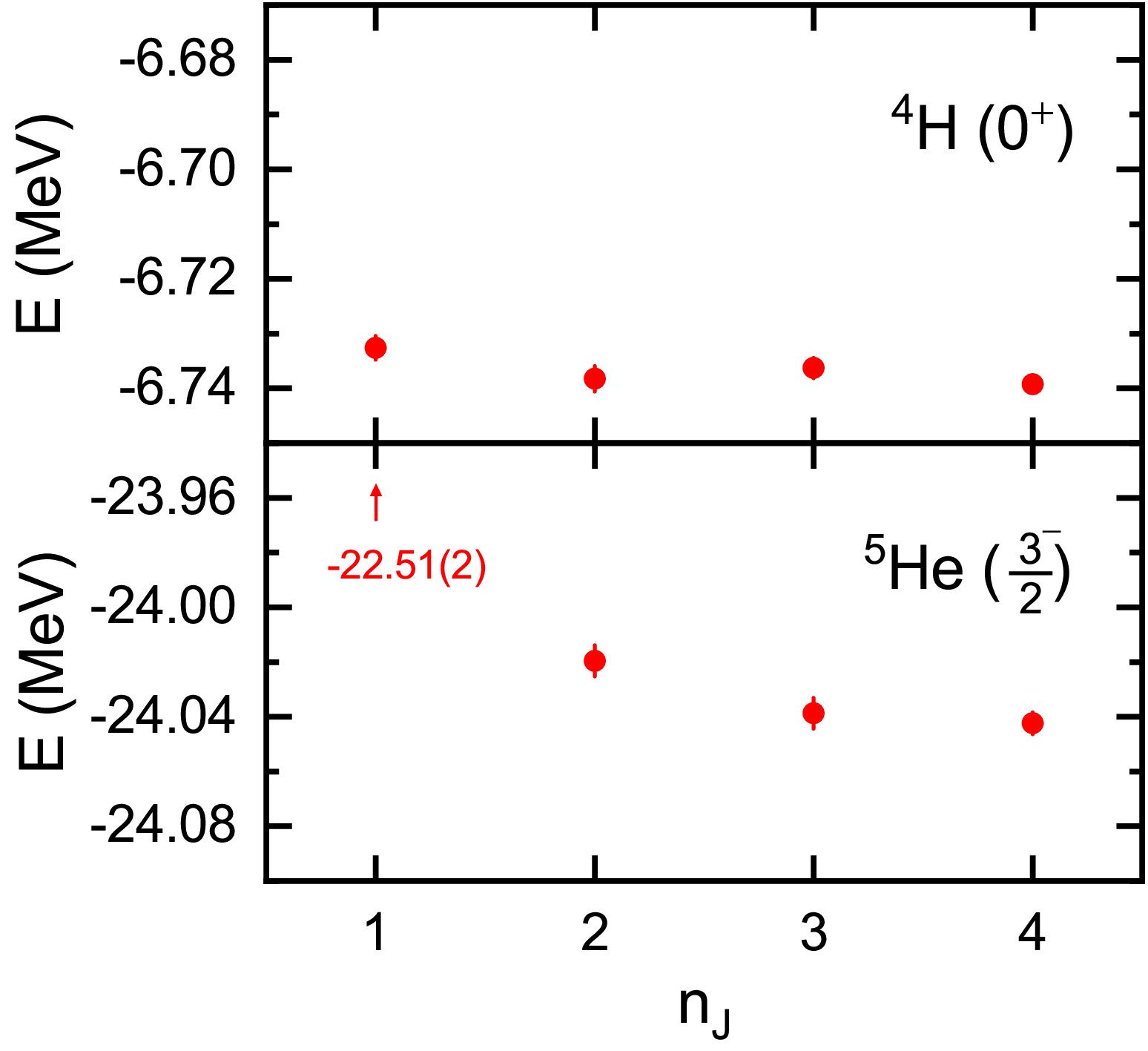}
    \caption{(Left panel) The ground-state energies of $^3$H and $^4$He obtained from VMC-NN calculations with the AV8$'$ Hamiltonian, as functions of the number of correlators $n_J$ [see Eq.~\eqref{eq.ansatz}]. 
    The Green's function Monte Carlo (GFMC)~\cite{Pieper2001Phys.Rev.C014001} and path-integral Monte Carlo (PIMC)~\cite{Chen2022Phys.Rev.C044327} results with the same AV8$'$ Hamiltonian are shown for comparison.
    The value under the arrow indicates the calculated ground-state energy of $^4$He with $n_J=1$. 
    (Right panel) Same as the left panel, but for the energies of $^4$H$(0^+)$ and $^5$He$(\frac{3}{2}^-)$ in a HO trap with $\omega=0.5$ MeV.}\label{fig.bound_states}
\end{figure}

In Fig.~\ref{fig.bound_states}, the $^3$H and $^4$He ground-state energies computed with the AV8$'$ Hamiltonian are shown as functions of $n_J$, the number of correlators in the wave function ans\"atze [Eq.~\eqref{eq.ansatz}].
In principle, the optimized variational energy should be non-increasing with $n_J$, since setting the weights of additional correlators to zero recovers the wave function ansatz with smaller $n_J$. 
In practice, small variations can arise from Monte Carlo fluctuations during the stochastic optimization of the wave function.

The results are benchmarked against the Green's function Monte Carlo (GFMC)~\cite{Pieper2001Phys.Rev.C014001} and path-integral Monte Carlo (PIMC)~\cite{Chen2022Phys.Rev.C044327} results for the same AV8$'$ interaction.\footnote{For $^4$He, to be consistent with the GFMC and PIMC results, only the one-photon Coulomb term is retained in the electromagnetic interactions and the two-photon Coulomb term (contributing less than 10 keV) is neglected.}
Overall, the VMC-NN results with $n_J\geq 2$ are compatible with the GFMC and PIMC results within several tens of keV.
Moreover, the VMC-NN method exhibits much smaller statistical errors because it reaches the solution in a variational way, avoiding the sign problem caused by the stochastic imaginary-time propagation in the GFMC and PIMC methods.

For $^3$H, the VMC-NN energy with $n_J=1$ is already consistent with the GFMC and PIMC results.
This demonstrates the effectiveness of the neural-network-based correlators in Eq.~\eqref{eq.corr} in capturing two- and three-body correlations.
The VMC-NN energy converges with $n_J=2$, and the $n_J\geq 2$ results are consistent with each other within the statistical error of $\sim 2$ keV.
For $^4$He, the VMC-NN energy with $n_J=1$ is significantly higher than the exact ground-state energy by about 1.5 MeV, due to the missing four-body correlations.
The VMC-NN energies with $n_J=3$ and $n_J=4$ are consistent with each other within the statistical error of $\sim 10$ keV.
They are consistent with the $^4$He energy from GFMC calculations, but slightly higher than the one from PIMC calculations.
A possible reason is that the PIMC calculations~\cite{Chen2022Phys.Rev.C044327} incorporate the charge-dependent correlations induced by the Coulomb interaction, while the GFMC~\cite{Pieper2001Phys.Rev.C014001} and present VMC-NN calculations do not.
In fact, if the Coulomb interactions are excluded, the VMC-NN energy obtained with the AV8$'$ Hamiltonian is $-25.897(5)$ MeV for $^4$He, in perfect agreement with the virtually exact hyperspherical harmonics (HH) results in Ref.~\cite{Kamada2001Phys.Rev.C044001}, $-25.90(1)$ MeV.

Figure~\ref{fig.bound_states} also depicts the VMC-NN energies for $^4$H and $^5$He in a HO trap with $\omega=0.5$ MeV, as functions of $n_J$.
Both energies show nice convergence with respect to $n_J$.
For $^4$H, the energy difference using $n_J=2$ and $n_J=3$ is 0$(2)$ keV, consistent with zero within 1$\sigma$.
For $^5$He, the energy difference using $n_J=3$ and $n_J=4$ is 10$(9)$ keV, consistent with zero within 1.2$\sigma$.
Therefore, we take $n_J=3$ for the VMC-NN calculations of $n$-$^3$H scattering, and $n_J=4$ for the $n$-$^4$He scattering phase shifts.

\subsection{Low-energy scattering phase shifts}\label{sec.IV.B}
\begin{figure*}[!htbp]
    \centering
    \includegraphics[width=0.45\linewidth]{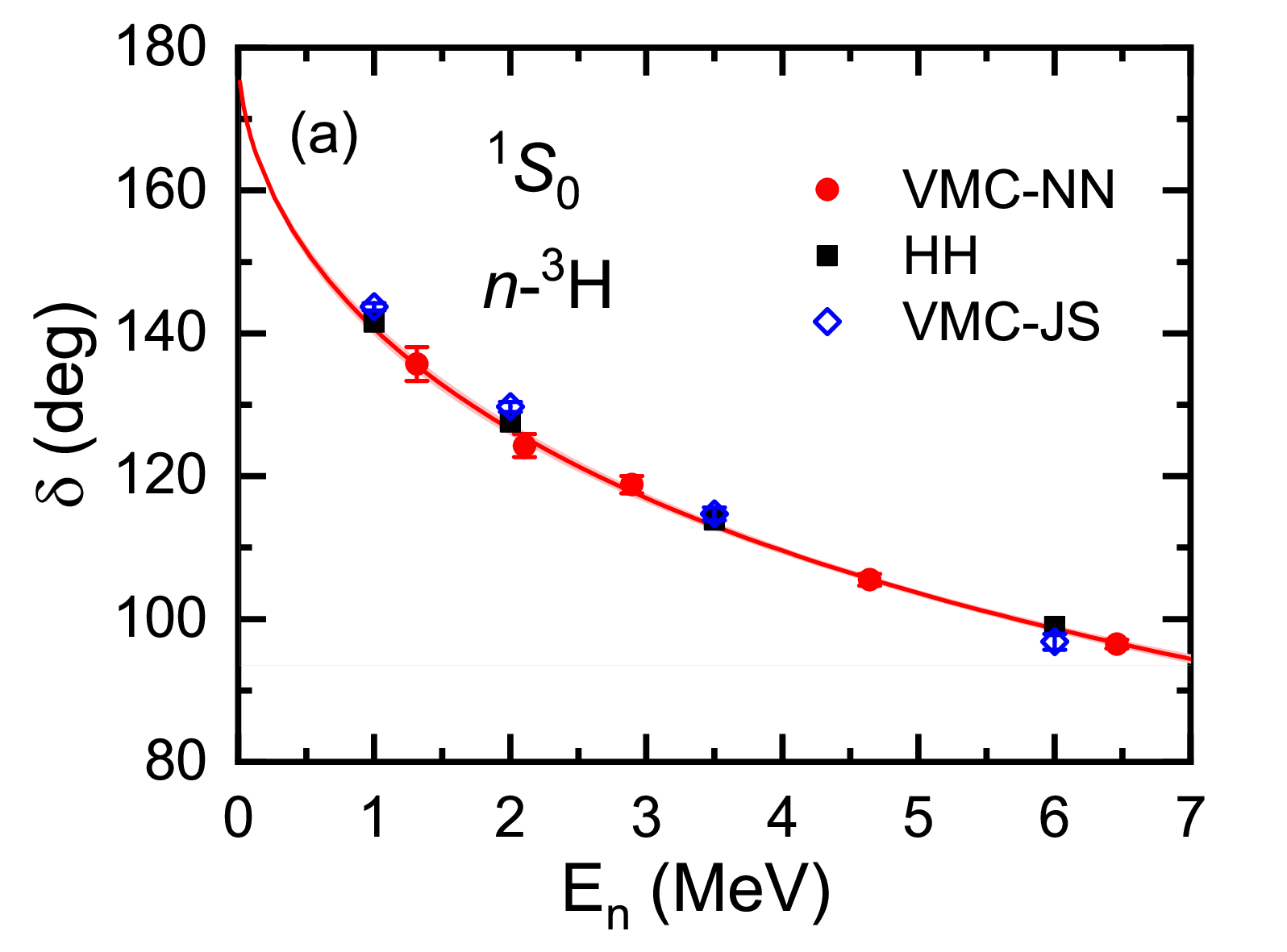}
    \includegraphics[width=0.45\linewidth]{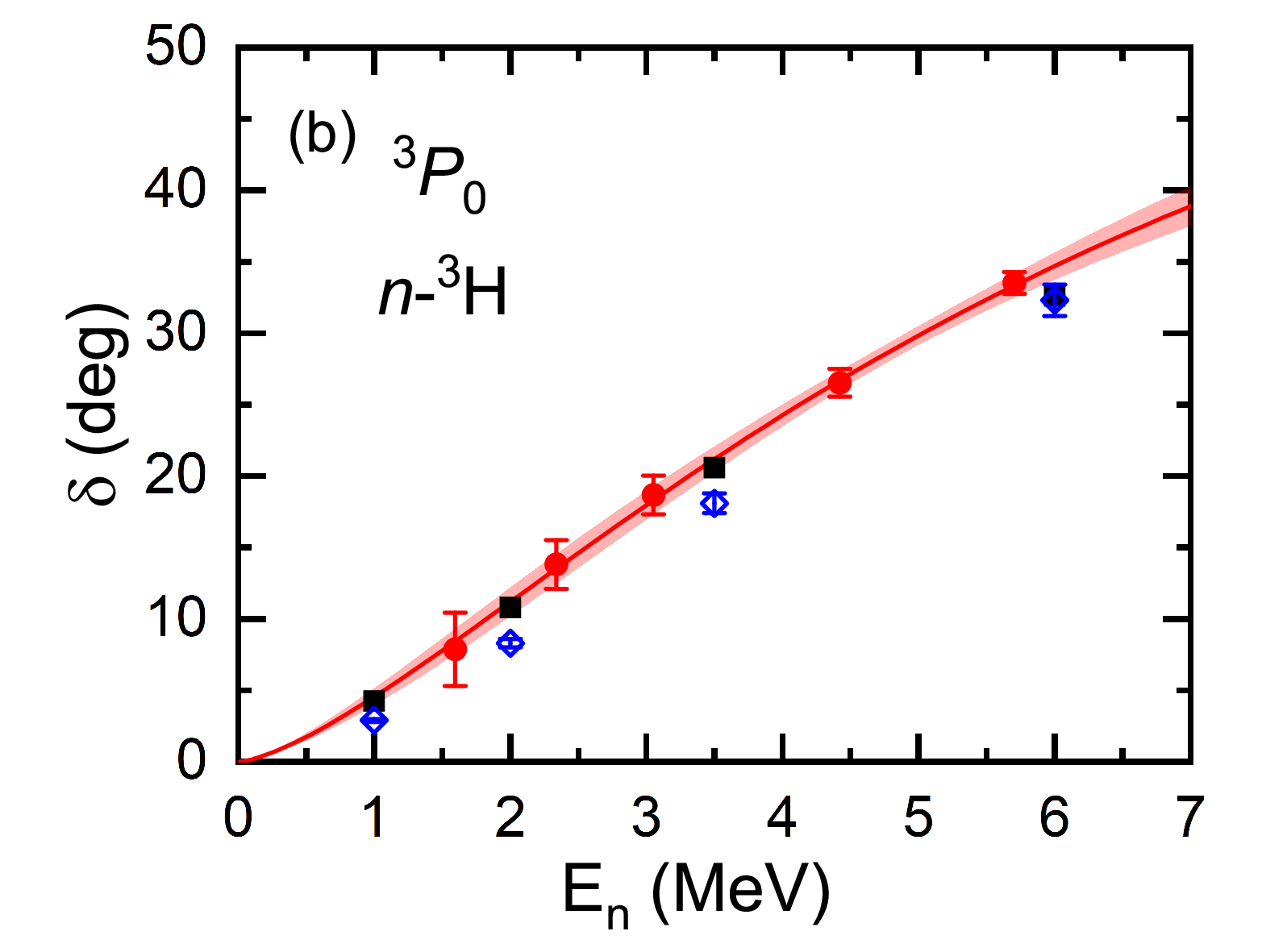}
    \caption{The single-channel phase shifts for $n$-$^3$H scattering with the AV18 Hamiltonian, computed from the VMC-NN method using the BERW formula, as functions of the neutron energy.
    For a given channel, each solid dot corresponds to a single VMC-NN calculation using a HO trap,
and it is derived from the BERW formula [Eq.~\eqref{eq.BERW}].
    In each channel, the five solid dots, from left to right, are obtained using different traps with $\omega=0.50$, 0.75, 1.00, 1.50, and 2.00 MeV, respectively.
    The solid lines and bands are obtained from fits to the discrete points with the effective range expansion truncated to $k^2$ [see Eq.~\eqref{eq.ERE}].
    Also shown are the phase shifts obtained from the hyperspherical harmonics (HH) method~\cite{Viviani2011PhysRevC.84.054010} and a previous variational Monte Carlo calculations with conventional Jastrow wave functions (VMC-JS)~\cite{Flores2023Phys.Rev.C034001}.}
    \label{fig.nH3}
\end{figure*}
Figure~\ref{fig.nH3} depicts the $^1S_0$ and $^3P_0$ phase shifts for $n$-$^3$H scattering with the AV18 Hamiltonian, computed from the VMC-NN method using the BERW formula, as functions of the neutron energy $E_n$.
The neutron energy is related to the center-of-mass energy by $E_n=\frac{A}{A-1}E_{\mathrm{c.m.}}$.
For a given channel, each solid dot corresponds to a single VMC-NN calculation using a HO trap,
and it is derived from the BERW formula [Eq.~\eqref{eq.BERW}].
The solid lines and bands are obtained by fitting the discrete VMC-NN points with the effective range expansion~\cite{Bethe1949Phys.Rev.76.3850}
\begin{eqnarray}\label{eq.ERE}
    k^{2l+1}\cot\delta(k)=-\frac{1}{a}+\frac{1}{2}rk^2+\sum_{i=2}^\infty v_ik^{2i},
\end{eqnarray}
where $a$, $r$, and $v_i$ denote the scattering length, effective range and shape parameters, respectively, and $l$ is the orbital angular momentum.
Here, the expansion is truncated up to $k^2$.
In general, the statistical error is larger for the phase shifts at smaller $E_n$.
This is because the phase shifts at smaller $E_n$ are obtained using smaller $\omega$, for which the phase shifts are more sensitive to the energy in the BERW formula (see Fig.~\ref{fig.BERW_illustration}). 

For comparison, Fig.~\ref{fig.nH3} also shows the phase shifts from the HH method with the same AV18 Hamiltonian~\cite{Viviani2011PhysRevC.84.054010}, which are well-benchmarked against other methods and can, thus, be regarded as virtually exact.
The $^1S_0$ phase shifts obtained with the VMC-NN method using the BERW formula agree with the HH results within 1$^\circ$.
Particularly, the good agreement at $E_n=6$ MeV suggests that the systematic error of the BERW formula remains small even when the scattering energy approaches the inelastic threshold of $^3$H.
For the $^3P_0$ channel, the phase shifts obtained with the VMC-NN method using the BERW formula also agree very well with the HH results for $E_n=1$, 2, and $3.5$ MeV, within the statistical error.
For $E_n=6$ MeV, the former is slightly larger by $2.1^\circ\pm1.0^\circ$ than the latter.
This discrepancy arises from the systematic error of the BERW formula, not from the VMC-NN calculations; the variational principle implies that the computed energy can only be higher than the true energy, so the error in the energy only lowers the phase shifts.
Nevertheless, such a discrepancy is fairly small, considering that $E_n=6$ MeV is already close to the inelastic threshold.

\begin{figure}[!htbp]
    \centering
    \includegraphics[width=0.5\linewidth]{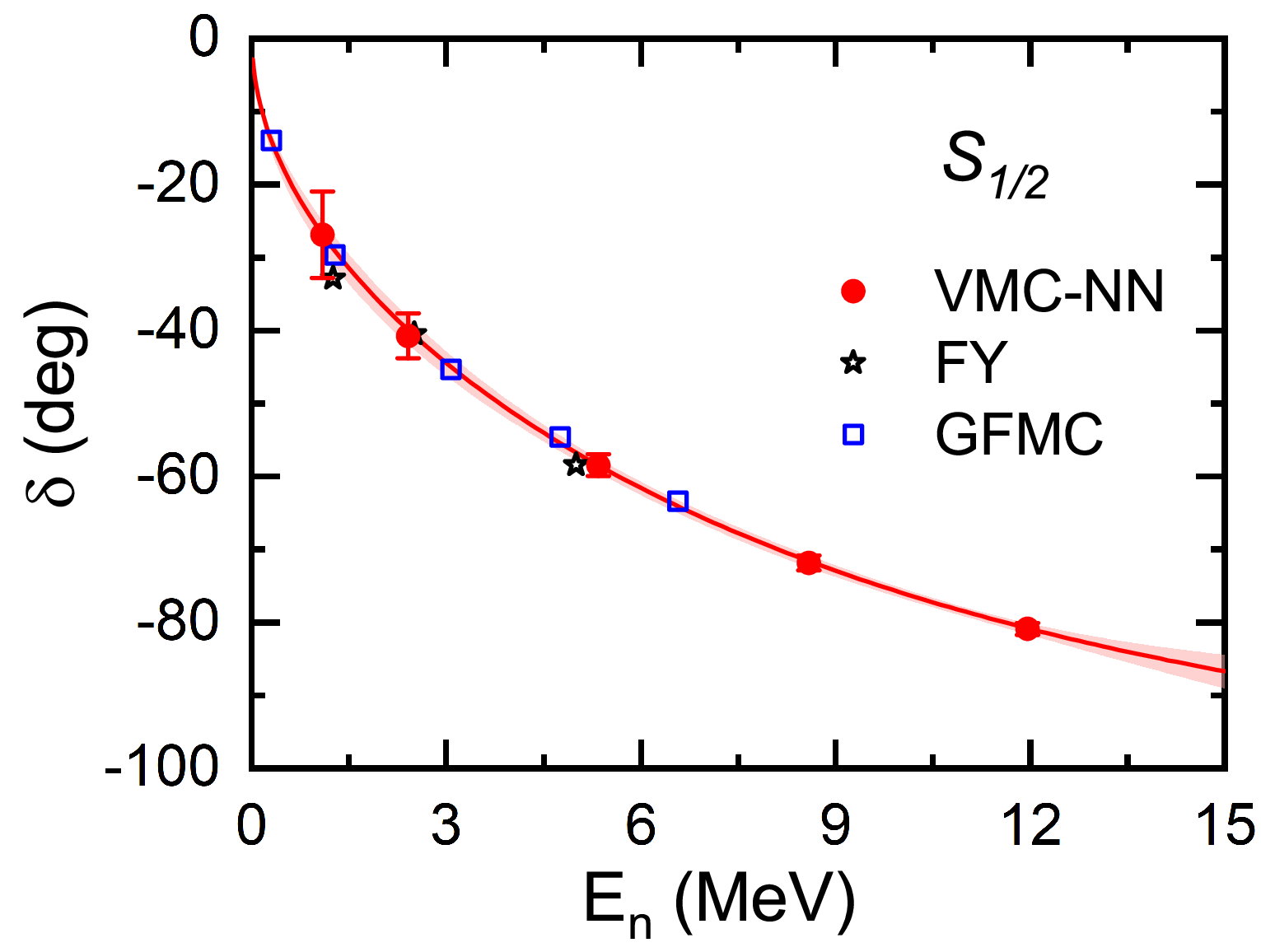}
    \caption{The $S_{1/2}$ channel phase shifts for $n$-$^4$He scattering with the AV18 Hamiltonian computed from the VMC-NN method using the BERW formula, as functions of the neutron energy.
    Each solid dot corresponds to a single VMC-NN calculation using a HO trap, and it is derived from the BERW formula [Eq.~\eqref{eq.BERW}].
    The five solid dots, from left to right, are obtained using different traps with $\omega=0.50$, 1.00, 2.00, 3.00, and 4.00 MeV, respectively.
    The solid line and band are obtained from a fit to the discrete points with the effective range expansion truncated to $k^6$ [see Eq.~\eqref{eq.ERE}].
    Also shown are the phase shifts obtained from the Green's function Monte Carlo calculations~\cite{Flores2025Phys.Rev.C014008} and the Faddeev-Yakubovsky calculations~\cite{Lazauskas2020Front.Phys.}.
    }
    \label{fig.nHe4.S12}
\end{figure}
In Fig.~\ref{fig.nHe4.S12}, the $S_{1/2}$ phase shifts of the $n$-$^4$He scattering are shown, computed with the AV18 Hamiltonian.
Each solid dot corresponds to a single VMC-NN calculation using a HO trap, and it is derived from the BERW formula [Eq.~\eqref{eq.BERW}].
We compare the present results to the previous results from the GFMC ~\cite{Flores2025Phys.Rev.C014008} and the FY calculations~\cite{Lazauskas2020Front.Phys.}.
We find a close agreement between the present results and both methods at low energies, $E_n\lesssim 6$ MeV.
This confirms the validity of the BERW formula for extracting phase shifts for low-energy few-nucleon scattering.
%In the present calculations, we extend the calculations to higher energies, and our analysis suggests that the systematic errors of the BERW formula are at $\pm 10$ percent level.

\begin{figure}[!htbp]
    \centering
    \includegraphics[width=0.45\linewidth]{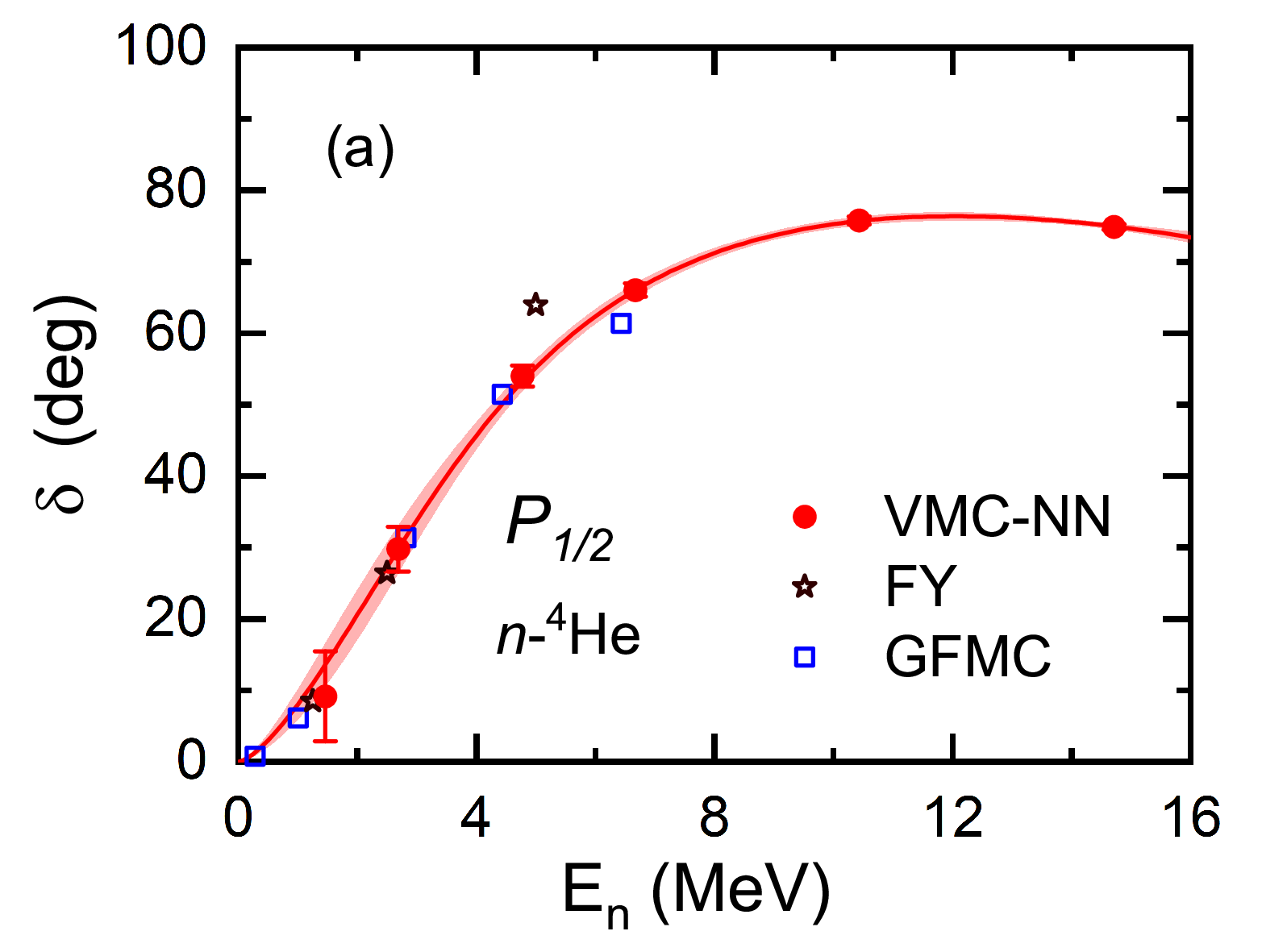}
    \includegraphics[width=0.45\linewidth]{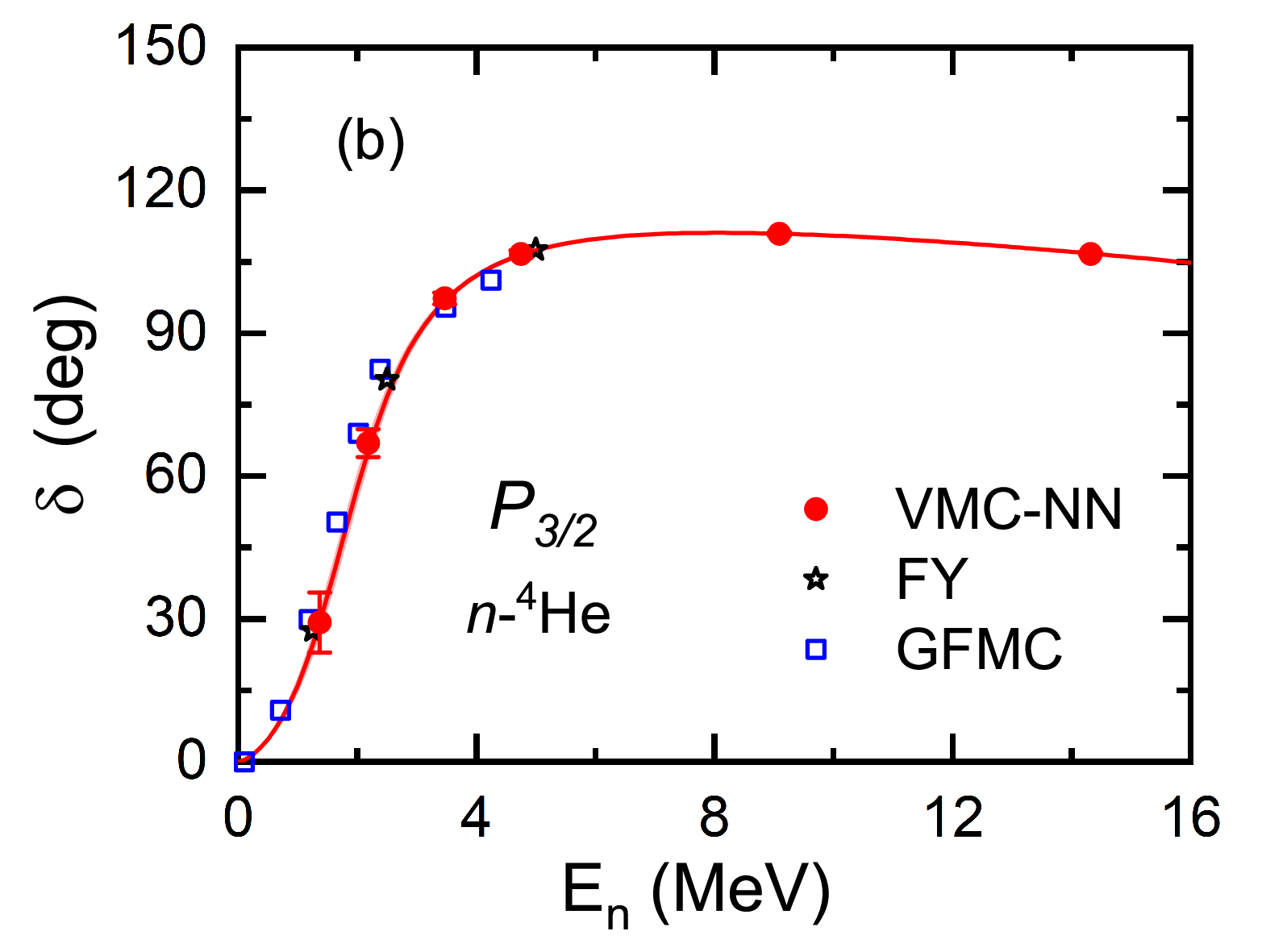}
    \caption{Same as Fig.~\ref{fig.nHe4.S12}, but for the $P_{1/2}$ and $P_{3/2}$ channels. 
    In $P_{1/2}$ channel, the six points, from left to right, are obtained using different traps with $\omega=0.50$, 1.00, 2.00, 3.00, 5.00, and 7.00 MeV, respectively.
    In $P_{3/2}$ channel, the six points, from left to right, are obtained using different traps with $\omega=0.50$, 1.00, 2.00, 3.00, 6.00, and 9.00 MeV, respectively.
    The solid lines are the fits to the discrete VMC-NN points with the effective range expansion truncated to $k^8$.
    }
    \label{fig.nHe4.P}
\end{figure}
Moving on to the $P$ wave $n$-$^4$He scattering, Fig.~\ref{fig.nHe4.P}(a) compares the $P_{1/2}$ phase shifts obtained from the present calculations to those from the GFMC and FY calculations.
For the phase shifts below 3 MeV, the results from all three calculations agree well with one another within $5^\circ$.
At $E_n\simeq5$ MeV, the present phase shift agrees with the GFMC result~\cite{Flores2025Phys.Rev.C014008}.
However, both of them appear to be lower than the FY result~\cite{Lazauskas2020Front.Phys.}.
We notice that, in the FY calculations, the systematic errors arise from the limitations of the basis size~\cite{Lazauskas2018PhysRevC.97.044002}, and the hard core and strong tensor force of AV18 result in relatively slow convergence in the FY calculations~\cite{Lazauskas2018PhysRevC.97.044002}.
%In the present calculations, the systematic errors arise from two aspects: the BERW formula for extracting the phase shifts and the VMC-NN energy used as input for the BERW formula.
%At this energy, the phase shifts are extracted using a HO trap with $\omega=2$ MeV.
%It corresponds to an oscillator length of $b=\sqrt{1/\mu\omega}\simeq 5$ fm, which is significantly larger than the interaction range and the $^4$He radius.
%Thus, we expect that the systematic error of the BERW formula is not responsible for the discrepancy.
%For the VMC-NN energy, the estimated accuracy is at $20$ keV level, while an error of at least $100$ keV is required to explain the discrepancy against the FY result.

In Fig.~\ref{fig.nHe4.P}(b), the computed $n$-$^4$He phase shifts in the $P_{3/2}$ channel are also shown.
The present results of the phase shifts at $E_n\leq 5$ MeV align closely with those from the previous GFMC and FY calculations.
%The present results for $E_n\leq 5$ MeV are obtained with HO frequency $\omega$ in the range 0.5-3 MeV.
This level of agreement is noteworthy, as it exceeds naive expectations.
When applying the BERW formula to $n$-$^4$He scattering, the systematic error originates from the two effects of the external HO trap: (1) on the interaction between the neutron and $^4$He and 
(2) on the many-nucleon wave function of $^4$He.
In Ref.~\cite{Zhang2020Phys.Rev.C051602}, the $n$-$^4$He scattering phase shifts in the $P_{3/2}$ channel were extracted using the BERW formula for a two-body $n$-$^4$He potential model.
The model treats $^4$He as a structureless particle, so it only takes into account the first effect.
The extracted phase shift deviates from the true two-body solution by $\approx10^\circ$, when $\omega=3$ MeV is adopted (Fig. 1(a) of Ref.~\cite{Zhang2020Phys.Rev.C051602}).
In contrast, the present five-body calculation takes both effects into account and, with $\omega=3$ MeV, the resulting phase shift ($E_n\simeq 5$ MeV) agrees with other five-body calculations within 3$^\circ$.
This suggests that taking into account both effects cancels part of the systematic error and, thus, improves the performance of the BERW formula.
In the future, it would be interesting to study other scattering processes to verify whether such good performance is a general feature.

\begin{figure}[!htbp]
    \centering
    \includegraphics[width=0.5\linewidth]{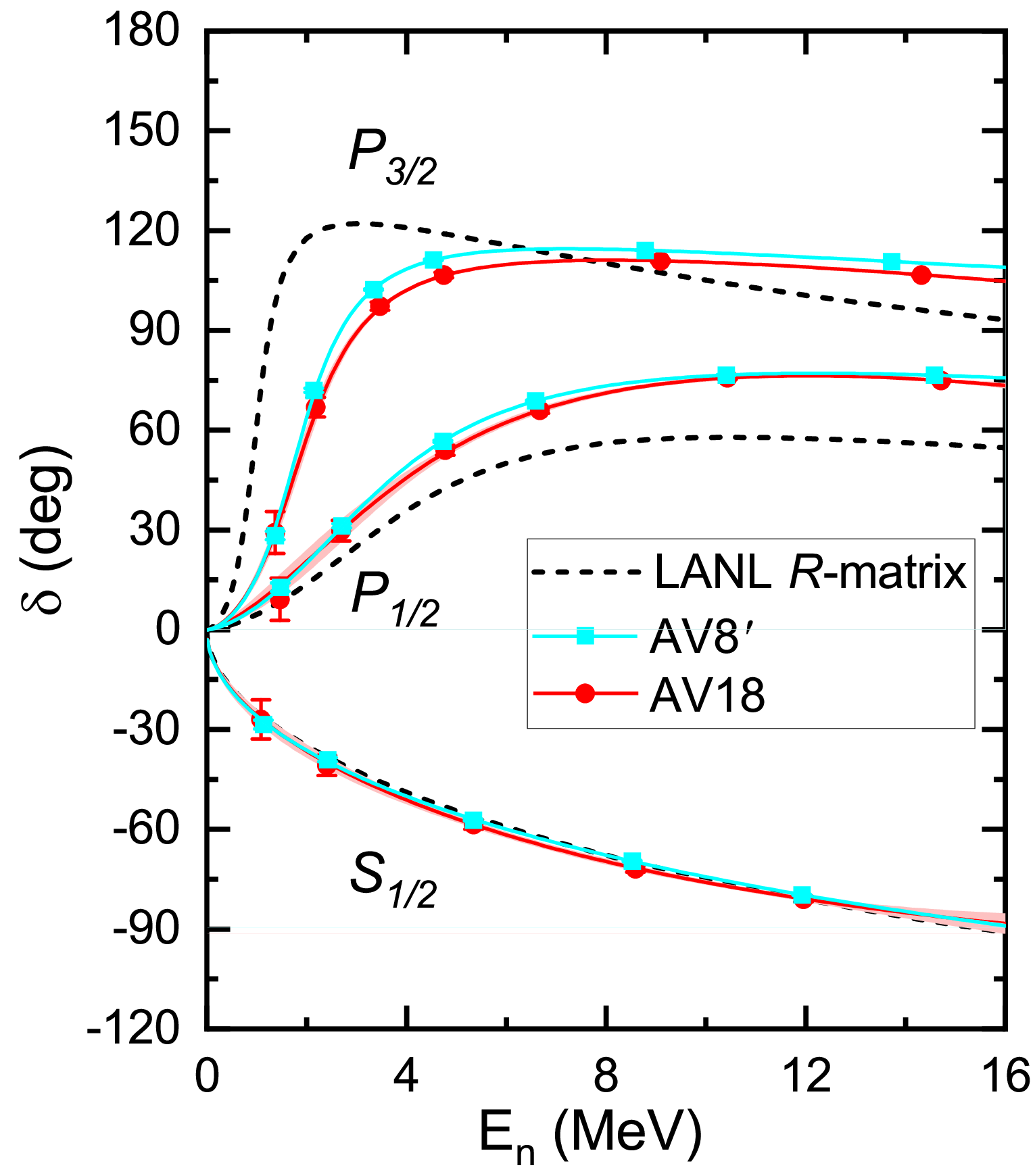}
    \caption{The $S$- and $P$-wave phase shifts of $n$-$^4$He scattering computed with the AV18 Hamiltonian and AV8$'$ Hamiltonian, compared to the $R$-matrix analysis of experimental data~\cite{Hale2025}.
    The solid lines and bands are obtained from fits to the discrete points with the effective range expansions [see Eq.~\eqref{eq.ERE}].
    }
    \label{fig.compare.exp}
\end{figure}
Finally, in Fig.~\ref{fig.compare.exp}, the $S$- and $P$-wave phase shifts of $n$-$^4$He scattering, computed with the AV18 and AV8$'$ Hamiltonians, are compared to the $R$-matrix analysis of experimental data~\cite{Hale2025}.
For the $S_{1/2}$ channel, both the AV18 and AV8$'$ phase shifts reproduce well the $R$-matrix phase shifts up to $E_n=16$ MeV.
Such an agreement suggests that the BERW formula remains valid even at relatively high scattering energies (large HO frequency $\omega$).
Note that this agreement simultaneously tests the nuclear Hamiltonian and the BERW extraction. 
A more rigorous assessment of the systematic errors of the BERW formula at large HO frequencies requires comparison with independent scattering calculations using the same AV18 Hamiltonian.
For the $P_{1/2}$ and $P_{3/2}$ channels, both the AV18 and AV8$'$ Hamiltonians underestimate the splitting between the phase shifts of the two channels.
This is consistent with the previous findings that the supplement of $3N$ interactions is essential for the correct description of this splitting~\cite{Nollett2007Phys.Rev.Lett.022502, Lynn2016Phys.Rev.Lett.062501}.
Compared to AV8$'$, AV18 yields slightly smaller $P_{1/2}$ and $P_{3/2}$ phase shifts.

\section{Summary and Outlooks}\label{sec.V}
The neural-network variational Monte Carlo approach, combined with the harmonic potential trap method, is employed to study elastic $n$-$^3$H and $n$-$^4$He scattering using the AV18 Hamiltonian.
First, we demonstrate the accuracy of the present neural-network variational Monte Carlo approach in obtaining energy spectra.
For the $A=3,4$ ground states, it can provide energies reaching levels of accuracy rivaling or even surpassing the diffusion quantum Monte Carlo approaches.
For the lowest states with given quantum numbers $J^\pi$ of the trapped systems, the convergence of the energies with respect to the variational space is at the level of several keV for $A=4$ and several tens of keV for $A=5$.
Moreover, the present approach avoids the sign problem caused by stochastic imaginary-time propagation and, thus, exhibits much smaller statistical errors than the diffusion quantum Monte Carlo approaches.

Then, from the energies of the trapped systems, we extract the elastic $n$-$^3$H and $n$-$^4$He scattering phase shifts via the BERW formula.
There are two principal sources of error in the BERW formula for nuclear many-body scattering: the effects of the harmonic potential trap (1) on the interaction between the projectile and the target and (2) on the many-nucleon wave function of the projectile and/or the target.
We provide a first analysis of the combined systematic error from both sources by comparing against existing calculations that use the same AV18 Hamiltonian and solve the scattering problem by imposing appropriate boundary conditions.
The present phase shifts are in excellent agreement with the existing results.
For $n$-$^3$H scattering phase shifts, the discrepancies with the virtually exact results~\cite{Viviani2011PhysRevC.84.054010} are less than 1$^\circ$ at $E_n\leq 4.5$ MeV and remain small even when approaching the inelastic threshold.
For $n$-$^4$He scattering phase shifts, the discrepancies against the previous results~\cite{Lazauskas2020Front.Phys., Flores2025Phys.Rev.C014008} are less than 5$^\circ$ at $E_n\leq 5$ MeV;
in the $S_{1/2}$ channel, the computed phase shifts also agree very well with the $R$-matrix phase shifts~\cite{Hale2025} up to the inelastic threshold.
Therefore, the present benchmark lays a solid foundation for the harmonic potential trap method in accurately extracting nuclear many-body scattering phase shifts.
Along this line, future work should provide a more quantitative analysis of the two sources of finite-trap corrections separately and examine their dependence on the harmonic potential trap frequency.

A promising future direction is to combine the neural-network variational Monte Carlo approach with the harmonic trap method to investigate $A>5$ scattering systems. 
While the present work has only solved the lowest states with given quantum numbers $J^\pi$ of the trapped systems, extending the neural-network variational Monte Carlo framework to excited states~\cite{Pfau2024Scienceeadn0137} would enable accurate determination of phase shifts at higher scattering energies. 
Furthermore, this extension would allow the extraction of phase shifts for scattering systems featuring (quasi)bound states, such as elastic $^4$He-$^4$He and $^4$He-$^{12}$C scattering.

%*********************************************************%
%-----------------------Summary---------------------------%
%*********************************************************%
% Acknowledgement
\begin{acknowledgments}
This work has been supported in part by the National Key R\&D Program of China (Contracts No. 2024YFA1612600, No. 2024YFE0109803), 
the National Natural Science Foundation of China (Grants No. 12475117, No. 12141501, and No. 12435006), the National Key Laboratory of Neutron Science and Technology (Grant No. NST202401016), and the High-performance Computing Platform of Peking University.
\end{acknowledgments}

%\bibliography{references}

\end{document}